\documentclass[letter]{aa}  
\usepackage[switch]{lineno}
\usepackage{amsmath}
\usepackage{booktabs}
\usepackage{threeparttable}
\usepackage{multirow}
\usepackage{tabularx}
\usepackage{threeparttable}
\usepackage{graphicx}
\usepackage{txfonts}
\usepackage[]{hyperref}
\hypersetup{unicode=true, colorlinks=true, linkcolor=[rgb]{0.0, 0.0, 1}, citecolor=[rgb]{0.0, 0.0, 1}, filecolor=[rgb]{0.0, 0.0, 1}, urlcolor=[rgb]{0.0, 0.0, 1}}
\usepackage{natbib}
\usepackage{scrhack} 
\begin{document} 

%\linenumbers

\title{Can the low-mass companion of PSR J1856$-$0039 be a thermonuclear electron-capture supernova remnant?}

     \author{Haifan Zhu
          \inst{1}\fnmsep\thanks{zhu@astro.rug.nl}
          \and
          Mariano M\'endez\inst{1}\fnmsep\thanks{mariano@astro.rug.nl}
          \and
          Wei Wang\inst{2}
          \and
          Pengfu Tian\inst{3}}

   \institute{Kapteyn Astronomical Institute, University of Groningen, P.O. BOX 800, 9700 AV Groningen, The Netherlands
   \and
   Department of Astronomy, School of Physics and Technology, Wuhan University, Wuhan 430072, China
\and
 Department of Physics, Guizhou Minzu University, Guiyang 550025, China  }

   \date{}

\date{Received XXX; accepted YYY}

\abstract
{PSR~J1856$-$0039 is a 2.36-hr binary whose unseen companion
has a mass of $1.185\pm0.022\,M_\odot$. The system has been
interpreted as a double neutron star. We examine whether
the companion could instead be a massive white dwarf formed
in a thermonuclear electron-capture supernova (tECSN).
We reconstruct the post-explosion orbit by evolving the
observed binary backward under gravitational-wave emission
over assumed formation ages of 0--1~Gyr. The reconstructed
orbits constrain the pre-explosion binary and the kick
imparted to the remnant. The pre-explosion mass and period
of a published binary-evolution model ($1.39\,M_\odot$
and 2.71~hr) admit an orbital solution with a minimum kick
of $23\,{\rm km\,s^{-1}}$ at the upper geometric age limit
of about 173~Myr. If the nominal $5.9^\circ$ angle inferred
from polarization is attributed to a kick-induced orbital
tilt, the minimum kick rises to about
$68\,{\rm km\,s^{-1}}$; this inference is model dependent.
At the same pre-explosion period, the ejecta and remnant
masses of a separate tECSN calculation that leaves a
$1.21\,M_\odot$ oxygen--neon--iron white dwarf also give
viable orbital solutions. A tECSN origin is compatible with
the orbital constraints. Whether the binary-evolution
progenitor actually undergoes such a deflagration and
produces the required remnant mass, mass loss, and recoil
remains to be determined.}

   \maketitle
%
%________________________________________________________________

\section{Introduction}
\label{sec:intro}
Precise neutron-star (NS) masses constrain the equation of
state of dense matter and the formation of compact remnants
\citep{Lattimer2012,OzelFreire2016,Chatziioannou2025}.
NSs above $2\,M_\odot$ constrain the maximum mass supported
against collapse
\citep{Antoniadis2013,Cromartie2020,romani2026psr},
while the low-mass population probes the minimum core mass
for collapse and the boundaries between supernova channels.
The inferred NS birth-mass distribution begins near
$1.1\,M_\odot$ and peaks around $1.27\,M_\odot$
\citep{You2025}. Three-dimensional neutrino-driven
iron-core-collapse simulations have produced an NS with
a gravitational mass of $1.192\,M_\odot$ and a kick of
order $100\,{\rm km\,s^{-1}}$ \citep{Muller2025},
showing that NS formation extends into the mass range
of the lightest compact companions in relativistic binaries.

PSR~J0453+1559 is a well-studied example in this regime.
Relativistic timing gives a companion mass of
$1.174\pm0.004\,M_\odot$, an orbital eccentricity of
$e=0.1125$, and an orbital period of 4.07~d
\citep{Martinez2015}. The system was originally interpreted as
a double-neutron-star binary, although timing alone does not
identify the physical nature of the unseen companion.
\citet{TaurisJanka2019} proposed that the secondary could instead
be a massive ONeFe white dwarf produced in a thermonuclear
electron-capture supernova (tECSN). In this channel, electron
captures trigger oxygen ignition in a near-Chandrasekhar ONe
core, followed by a deflagration that only partially disrupts the
star and leaves a bound remnant. Multidimensional simulations
indeed produce ONeFe remnants extending into the
$\sim1.2\,M_\odot$ range
\citep{jones2016electron,jones2019remnants}. The production of comparably
low-mass NSs in neutrino-driven core-collapse simulations
\citep{Muller2025} means that the companion mass by itself does
not distinguish between the two possibilities. The nature of the
PSR~J0453+1559 companion consequently remains unsettled, and it
continues to be discussed as a possible tECSN-related system
\citep{wang2026formation}.

PSR~J1856$-$0039 has a companion mass similar to that of
PSR~J0453+1559 but an orbital period of only 2.36~hr.
Relativistic timing indicates a companion mass of about
$1.19\,M_\odot$ and orbital decay consistent with
gravitational-wave emission, with a merger timescale
of about 82~Myr \citep{Yang2026}. Although its eccentric
orbit and other observed properties favor a
double-neutron-star interpretation, its low companion
mass raises the possibility of a bound tECSN remnant.
Gravitational-wave emission has altered this compact
binary's period and eccentricity since the second explosion,
so testing this possibility requires reconstructing the
immediate post-explosion orbit. In this Letter, we evolve
the observed orbit backward over a range of assumed formation
ages, constrain the pre-explosion binary and natal kick,
and compare the allowed solutions with published
binary-evolution and tECSN models.
%PSR~J1856$-$0039 occupies almost the same companion-mass regime
%in a much more compact binary. Long-term radio timing of the
%system revealed several post-Keplerian effects, including
%relativistic periastron advance, Einstein delay, and orbital
%decay, allowing \citet{Yang2026} to obtain precise constraints
%on the component masses. Their timing solution was interpreted
%in terms of a double-neutron-star system with an unusually low
%total mass and a secondary of about $1.19\,M_\odot$, close to
%the companion mass of PSR~J0453+1559. 

%PSR~J1856$-$0039 has an
%orbital period of only 2.36~hr, and its measured orbital decay
%agrees with the general-relativistic prediction for
%gravitational-wave emission, and the
%corresponding merger timescale is about 82~Myr
%\citep{Yang2026}. Its low companion mass admits the same basic
%question raised for PSR~J0453+1559: whether the secondary must
%be a low-mass NS or could instead be a massive bound remnant of
%a tECSN. The much shorter orbit adds an important complication,
%because gravitational-wave emission has modified the orbital
%period and eccentricity since the second explosion. Testing
%a tECSN origin for PSR~J1856$-$0039 therefore requires the
%post-explosion orbit to be reconstructed from the present binary
%rather than identified directly with the currently observed
%orbit. 
%__________________________________________________________________
\section{Method and Results}
\label{method}

\subsection{Orbital Reconstruction}
We adopt the relativistic timing solution of
PSR~J1856$-$0039 from \citet{Yang2026}, with
$M_{\rm tot}\simeq2.48841\,M_\odot$ and an unseen
companion mass of $M_{\rm rem}\simeq1.185\,M_\odot$.
We denote the pulsar mass by
$M_{\rm PSR}=M_{\rm tot}-M_{\rm rem}$ and do not assume the
nature of the unseen remnant in the orbital calculation.

Tides during mass transfer are expected to have circularized
such a compact pre-explosion binary. We first consider an
instantaneous, spherically symmetric second explosion with
no remnant kick ($w=0$). For a circular pre-explosion orbit
\citep{Bhattacharya1991,TaurisJanka2019}, 
\begin{equation}
P_{\rm birth}
=
P_{\rm pre}
\frac{\mu}{(2\mu-1)^{3/2}},
\qquad
e_{\rm birth}
=
\frac{1-\mu}{\mu},
\label{eq:symmetric}
\end{equation}
where
$\mu=(M_{\rm PSR}+M_{\rm rem})/(M_{\rm PSR}+M_{\rm pre})$.
Here $M_{\rm pre}$ is the mass of the exploding star
immediately before the second explosion.

\begin{figure}
    \centering
    \includegraphics[width=0.75\columnwidth]{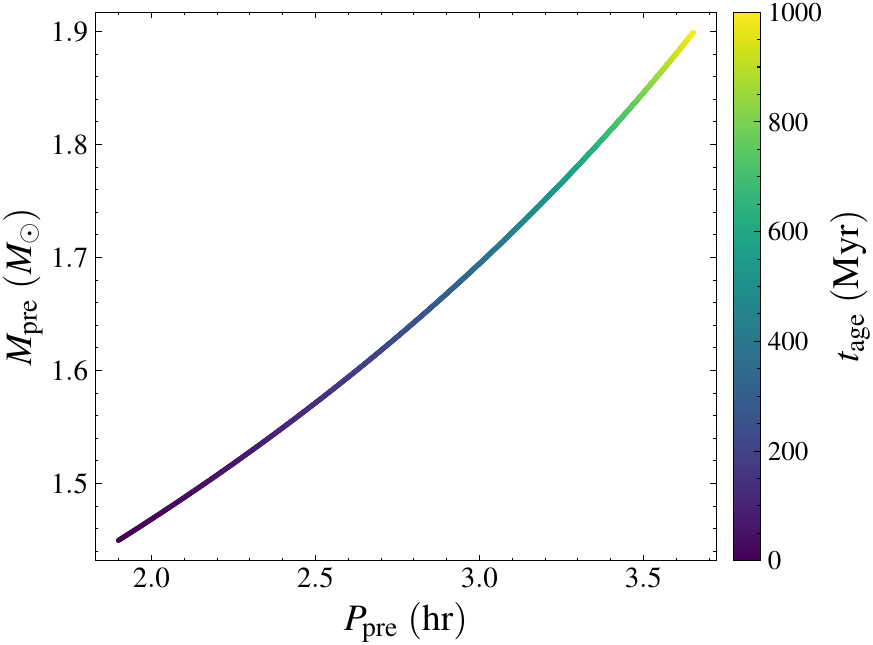}
\caption{Zero-kick progenitor sequence for PSR~J1856$-$0039 in the
$(P_{\rm pre},M_{\rm pre})$ plane. The color indicates the
formation age $t_{\rm age}$ obtained by evolving the observed
orbit backward under gravitational-wave emission. 
}

    \label{fig:fig1}
\end{figure}

Because PSR~J1856$-$0039 has a 2.36-hr orbit and a measurable
orbital decay consistent with gravitational-wave emission
\citep{Yang2026}, its present orbit cannot in general be
identified with the immediate post-explosion orbit. For each
assumed formation age $t_{\rm age}$, we need to integrate the
Peters equations \citep{Peters1964} backward from the observed
$(P_{\rm now}= 2.36\, {\rm hr},e_{\rm now}= 0.106)$ to obtain
$(P_{\rm birth},e_{\rm birth})$. 
In the symmetric limit, the corresponding pre-explosion mass
and orbital period are
\begin{equation}
M_{\rm pre}
=
M_{\rm rem}
+
e_{\rm birth}
(M_{\rm PSR}+M_{\rm rem}),~~
P_{\rm pre}
=
P_{\rm birth}
\frac{(1-e_{\rm birth})^{3/2}}
     {(1+e_{\rm birth})^{1/2}} .
\label{eq:symmetric_solution}
\end{equation}
With no independent estimate of the formation age, we explore
$0 \le t_{\mathrm{age}} \le 1\ $~Gyr, which comfortably encloses the
characteristic age of the pulsar, $\tau_{\mathrm{c}} = 568$~Myr
\citep{Yang2026}. As $t_{\rm age}$ varies, the
corresponding zero-kick solutions trace a continuous sequence in
the $(M_{\rm pre},P_{\rm pre})$ plane, as shown in
Fig.~\ref{fig:fig1}. Over this age range, the inferred
pre-explosion parameters span approximately
$M_{\rm pre}\simeq1.45$--$1.90\,M_\odot$ and
$P_{\rm pre}\simeq1.9$--$3.6$~hr.

The newly formed remnant may receive a natal kick. The kick changes
the relative velocity at the time of the explosion and hence the
orbital energy and angular momentum of the binary
\citep{Hills1983,Brandt1995effects,TaurisTakens1998}.
The post-explosion orbit therefore depends on both the mass loss
and the kick vector. A kick can widen or tighten the orbit, change
its eccentricity, or, if sufficiently large, disrupt the binary.
Once a non-zero kick is allowed, a given post-explosion orbit can
correspond to a range of pre-explosion configurations.

We allow the remnant to receive a kick
$\boldsymbol{w}$ and follow the standard treatment of
instantaneous mass loss and natal kicks
\citep{Hills1983,TaurisTakens1998}. For a given
$(M_{\rm pre},P_{\rm pre},t_{\rm age})$, the circular
pre-explosion orbit fixes the separation $r_{\rm pre}$ and the
orbital velocity $v_{\rm pre}$ at the moment of the explosion.
Since the stellar positions do not change during an instantaneous
explosion, this separation must be compatible with the
reconstructed birth orbit. This requires
\begin{equation}
a_{\rm birth}(1-e_{\rm birth})
\leq r_{\rm pre}\leq
a_{\rm birth}(1+e_{\rm birth}),
\label{eq:geometry}
\end{equation}
so that $r_{\rm pre}$ lies between the periastron and apastron
distances of the birth ellipse \citep{flannery1975origin,kalogera1996orbital,dewi2003late}.

At the same separation, the radial and tangential velocities
required by the reconstructed birth orbit, $v_r$ and $v_t$, are
obtained from its orbital energy and angular momentum
\citep{kalogera1996orbital}. The pre-explosion orbit is circular, with
velocity $v_{\rm pre}$ in the tangential direction. Minimizing
over the orientation of the kick, the smallest velocity change
that connects the two orbits is
\begin{equation}
w_{\rm min}
=
\left[
v_r^2+(v_t-v_{\rm pre})^2
\right]^{1/2}.
\label{eq:wmin}
\end{equation}

For each pre-explosion configuration, we minimize the
required kick over all formation ages within
$0\leq t_{\rm age}\leq1$~Gyr that satisfy
Eq.~(\ref{eq:geometry}):
\begin{equation}
\left[\min_{t_{\rm age}} w_{\rm min}\right]
(M_{\rm pre},P_{\rm pre})
=
\min_{t_{\rm age}}
w_{\rm min}(M_{\rm pre},P_{\rm pre},t_{\rm age}).
\label{eq:lower_envelope}
\end{equation}
We denote the age at which this minimum is attained
by $t_*$.

\begin{figure*}
    \centering
    \includegraphics[scale=0.6]{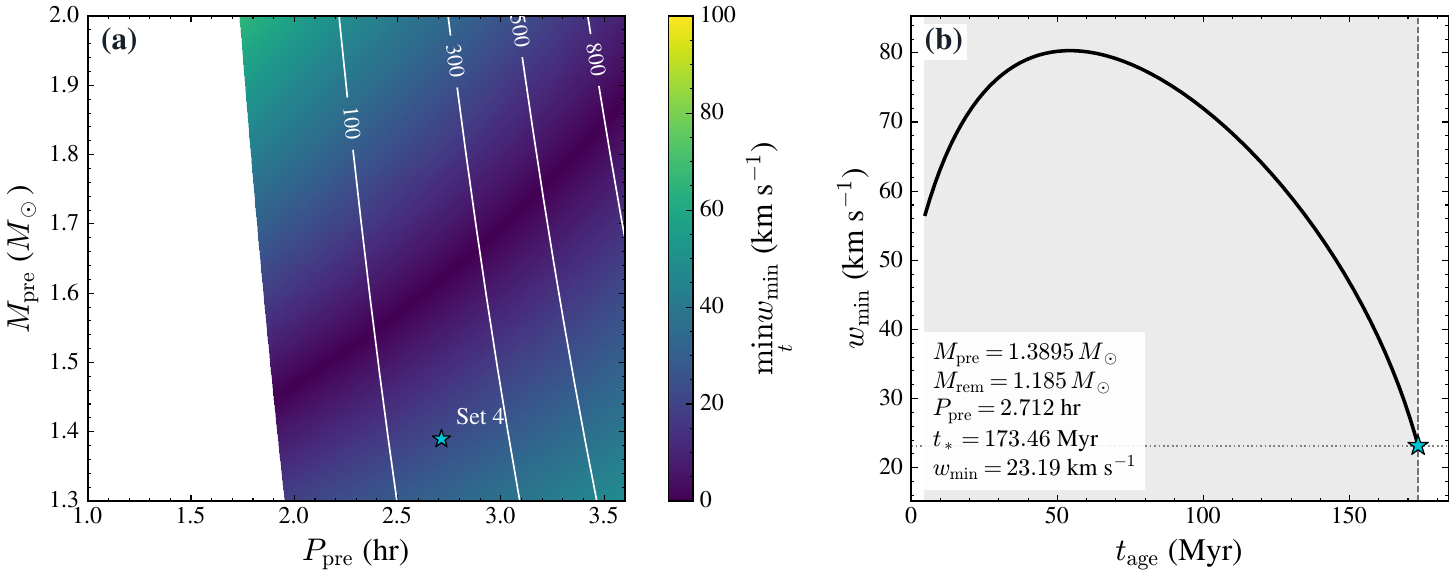}
    \caption{Orbital constraints on the progenitor of
PSR~J1856$-$0039.
(a) Minimum kick velocity,
$\min_{t_{\rm age}} w_{\rm min}(M_{\rm pre},P_{\rm pre},t_{\rm age})$,
obtained by minimizing continuously over all geometrically allowed
formation ages within $0\leq t_{\rm age}\leq1$~Gyr, with no imposed
orbital-plane tilt. The white contours indicate $t_*$, the age at
which the minimum is attained. Blank regions contain no geometrically
allowed solution within the adopted age range. The cyan star marks the
\textit{Set~4} orbital benchmark of \citet{guo2024electron}, with
$M_{\rm pre}=1.3895\,M_\odot$ and $P_{\rm pre}=2.712$~hr.
(b) Minimum kick velocity as a function of formation age for the
\textit{Set~4} benchmark. The grey region denotes the allowed age interval,
$4.77$--$173.46$~Myr. The absolute minimum,
$w_{\rm min}=23.19$~km~s$^{-1}$, is attained at the upper geometric
boundary, $t_*=173.46$~Myr, and is marked by the cyan star. }
    \label{fig:fig2}
\end{figure*}

%We scan $1.3\leq M_{\rm pre}/M_\odot\leq2$ and
%$1.0\leq P_{\rm pre}/{\rm hr}\leq3.6$.
Figure~\ref{fig:fig2}(a) shows the resulting minimum
kicks, with white contours indicating $t_*$.
This is an existence map, not a likelihood map:
neither the minimum kick nor its associated age
is assigned a probability. Blank regions have no
geometrically allowed solution within the adopted
age range. Viable solutions extend to the lower
mass boundary, and $t_*$ generally increases
toward longer $P_{\rm pre}$.

\begin{figure*}
    \centering
    \includegraphics[scale=0.6]{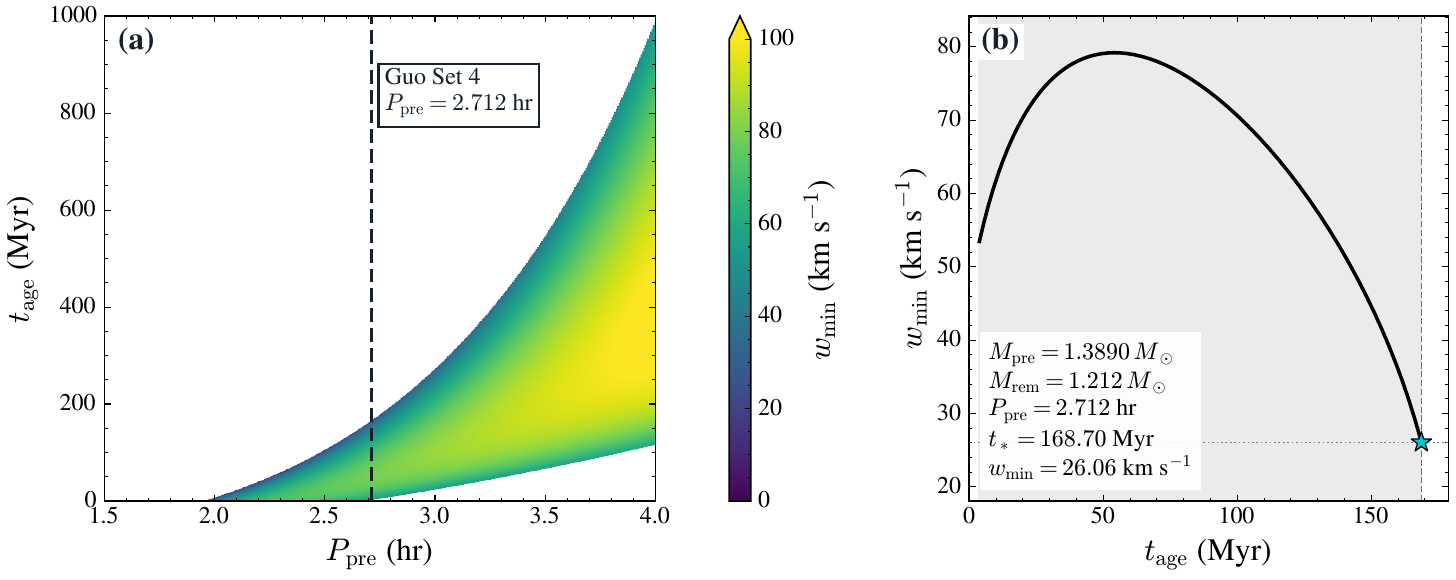}
    \caption{Orbital solutions using the \textit{G15} pre-explosion and remnant
masses of \citet{jones2019remnants},
$M_{\rm pre}=1.389\,M_\odot$ and $M_{\rm rem}=1.212\,M_\odot$.
(a) Minimum required kick, $w_{\min}$, as a function
of $P_{\rm pre}$ and $t_{\rm age}$ at the fixed
\textit{G15} masses. Unlike Fig.~\ref{fig:fig2}(a),
the age dependence is shown rather than minimized over.
White regions have no geometrically allowed solution.
The dashed line marks the $P_{\rm pre}=2.712$~hr
period of \textit{Set~4}, used for comparison;
\textit{G15} does not specify a binary orbit. 
(b) $w_{\min}$ along this period. The grey region marks the
allowed ages, $3.77$--$168.70$~Myr. The cyan star marks the
minimum, $26.06\,{\rm km\,s^{-1}}$, at $168.70$~Myr.}
    \label{fig:fig3}
\end{figure*}
\subsection{Comparison with progenitor and explosion models}
The orbital reconstruction is purely dynamical. For a specified pre-explosion configuration, $(M_{\rm pre},P_{\rm pre})$, it determines whether instantaneous mass loss and a natal kick can produce the reconstructed birth orbit of PSR~J1856$-$0039. We find numerous viable solutions at
$M_{\rm pre}\simeq1.3$--$1.4\,M_\odot$,
with moderate minimum kicks over a range of
formation ages.

For comparison, \textit{Set~4} of \citet{guo2024electron} provides a specific binary-evolution endpoint with a final metal-core mass of $1.389\,M_\odot$ and a remaining helium-envelope mass of $5\times10^{-4}\,M_\odot$. We retain the designation ``\textit{Set~4}'' used in their paper. Its total pre-explosion donor mass is therefore $M_{\rm pre}=1.3895\,M_\odot$, and its pre-explosion orbital period is $P_{\rm pre}=0.113\,{\rm d}=2.712\,{\rm hr}$. This configuration is marked by the cyan star in Fig.~\ref{fig:fig2}(a).

For \textit{Set~4}, geometrically allowed solutions exist for $4.77\leq t_{\rm age}/{\rm Myr}\leq173.46$ (Fig.~\ref{fig:fig2}b). The minimum required kick rises from $56.66\,{\rm km\,s^{-1}}$ at the lower age boundary to $80.32\,{\rm km\,s^{-1}}$ at $t_{\rm age}\simeq54.3$~Myr, before declining to $23.19\,{\rm km\,s^{-1}}$ at the upper age boundary. The upper age limit for \textit{Set~4} occurs when the
reconstructed periastron distance equals the fixed
pre-explosion separation $r_{\rm pre}$, beyond which it
exceeds $r_{\rm pre}$ and Eq.~(\ref{eq:geometry}) cannot be
satisfied. This limit remains consistent with
$\tau_{\rm c}=568$~Myr, since the characteristic age of a
recycled pulsar generally overestimates the time elapsed
since the second explosion. At intermediate ages, the post-explosion orbit has a non-zero radial velocity at that separation, which contributes to the larger kick required there. The lowest-kick solution lies at the upper geometric
age boundary, but kicks below $30\,{\rm km\,s^{-1}}$
are obtained over $t_{\rm age}\simeq168.4$--$173.46$~Myr.
Allowing kicks below $40\,{\rm km\,s^{-1}}$ extends this interval approximately $158.6$--$173.46$~Myr.

Taken together, the two panels show that the pre-explosion mass
and period of \textit{Set~4}, near the lower ECSN core-mass boundary
identified by \citet{guo2024electron}, admit a dynamical solution
for PSR~J1856$-$0039 with the adopted component masses. Taking
$M_{\rm pre}=1.3895\,M_\odot$ and $M_{\rm rem}=1.185\,M_\odot$
gives an effective mass loss of $0.2045\,M_\odot$ in our orbital
model. At the upper geometric age limit,
$t_{\rm age}=173.46$~Myr, the minimum required kick is
$23.19\,{\rm km\,s^{-1}}$. The reconstructed birth orbit, with
$P_{\rm birth}=3.70$~hr and $e_{\rm birth}=0.166$, evolves to the
observed orbit under gravitational-wave emission.
In Sect.~\ref{DISCUSSION}, we consider whether the
\textit{Set~4} progenitor could follow the tECSN pathway discussed
by \citet{guo2024electron} and leave a bound ONeFe
white dwarf.

To further illustrate this possibility, we consider the \textit{G15} tECSN model proposed by \citet{jones2016electron,jones2019remnants}, adopting the same model designation as in their original work. This model ejects $0.177\,M_\odot$ of material and leaves behind a bound ONeFe white dwarf with a mass of $1.212\,M_\odot$. The sum of these two components is $1.389\,M_\odot$, which is essentially consistent with the metal-core mass of the \textit{Set~4} model. The $1.212\,M_\odot$ remnant is
$0.027\,M_\odot$ heavier than the measured
$1.185\pm0.022\,M_\odot$ companion of
PSR~J1856$-$0039 \citep{Yang2026}, a difference of about
$1.2$ times the quoted observational uncertainty.

Figure~\ref{fig:fig3}(a) shows the orbital solutions obtained
with its mass budget over a range of pre-explosion periods and
ages. Solutions first appear at $P_{\rm pre}\simeq1.93$~hr; the
dashed line marks the $2.712$~hr period of \textit{Set~4}. At this period,
the allowed ages run from $3.77$ to $168.70$~Myr
(Fig.~\ref{fig:fig3}b). The required kick rises to a broad
maximum near $54$~Myr, then falls to
$26.06\,{\rm km\,s^{-1}}$ at the upper age limit. The latter
solution has $P_{\rm birth}=3.68$~hr and $e_{\rm birth}=0.165$.

At the \textit{Set~4} period, the two mass budgets
give similar minimum kicks and reconstructed birth
orbits. The orbital solutions are compatible
with a \textit{Set~4}-like progenitor and a
\textit{G15}-like tECSN mass budget. Whether the
\textit{Set~4} core would actually leave a bound
ONeFe white dwarf remains uncertain: the outcome
depends on the ignition conditions and flame evolution
\citep{holas2026drawing}.

\section{Discussion}
\label{DISCUSSION}

\subsection{Natal kicks and orbital constraints}

For the tECSN interpretation, the relevant question is
whether a partial oxygen deflagration can impart a recoil
of tens of ${\rm km\,s^{-1}}$ to a bound ONeFe white dwarf.
For the proposed white-dwarf interpretation of
PSR~J0453+1559, \citet{TaurisJanka2019} estimated that a
kick above $69\,{\rm km\,s^{-1}}$ would be required if the
second explosion alone supplied the inferred systemic
motion. With their adopted masses and an ejecta speed of
$10^4\,{\rm km\,s^{-1}}$, a $70\,{\rm km\,s^{-1}}$ kick
corresponds to a net ejecta momentum asymmetry of about
$2.7\%$. This is a momentum estimate, rather than a
recoil calculated from an oxygen-deflagration simulation.
Moreover, \citet{Muller2025} questioned whether such a
deflagration could produce the assumed ejecta asymmetry,
given the small density contrast across the subsonic flame
and the limited large-scale asymmetry of the ashes.

Simulations of collapsing ECSNe and iron-core collapse
instead calculate kicks of newly formed neutron stars.
Collapsing ECSN models yield kicks of at most a few
${\rm km\,s^{-1}}$ \citep{Janka2017,GessnerJanka2018},
whereas iron-core-collapse models have produced kicks of
about $60$ and $100\,{\rm km\,s^{-1}}$
\citep{janka2024interplay,Muller2025}. But none of these simulations calculates the recoil of a
white dwarf left bound after an oxygen deflagration.

The polarization analysis of PSR~J1856$-$0039 gives a spin--orbit misalignment lower bound of $|\zeta-i|=5.9^\circ\pm3.4^\circ$ \citep{Yang2026}. If the pulsar spin was aligned with the orbital angular momentum before the explosion, this angle can be interpreted as the tilt of the orbital plane induced by the natal kick \citep{wex2000constraints,cameron2023new}. Adopting the nominal value of $5.9^\circ$ increases the minimum kick in Fig.~\ref{fig:fig2}(b) from $23.19$ to $68.3\,{\rm km\,s^{-1}}$, with the minimum still occurring at the upper geometric age boundary.  But the polarization-derived angle is model dependent \citep{Yang2026,xu2025chinese}, and any spin-orbit misalignment already present before the explosion would alter the fraction of the observed tilt that can be attributed to the kick. A more precise determination of the spin--orbit angle would therefore provide a useful test of whether an out-of-plane kick is required.

\subsection{A possible tECSN origin}

\citet{guo2024electron} list \textit{Set~4} as an ECSN progenitor
because its ONe core reaches $^{20}$Ne electron capture. Their
stellar model stops at this point, and their subsequent binary
calculations assume neutron-star formation. In Sect.~5.3, they
note that electron capture may instead be followed by a
thermonuclear oxygen deflagration that ejects part of the core
and leaves a white dwarf. This occurs in the lower-density
three-dimensional models of \citet{jones2016electron}; their
highest-density model collapses.

Which outcome applies to \textit{Set~4} depends on the conditions when
the oxygen flame starts. The $^{20}$Ne capture rate affects the
onset of burning \citep{kirsebom2019discovery}, while the ignition
location and flame speed affect its subsequent evolution
\citep{leung2020electron,holas2026drawing}. Across 56 three-dimensional
models, \citet{holas2026drawing} place the explosion--collapse
transition at
$\log_{10}(\rho_{\rm c,ign}/\mathrm{g\,cm^{-3}})
\simeq10.0$--$10.15$. \cite{guo2024electron} does not give an ignition density
for \textit{Set~4}. It is worth noting that the spin period predicted for \textit{Set~4} differs substantially from that of PSR~J1856$-$0039. However, the reported minimum spin period of $P_{\rm spin}^{\min}=40.6\,\mathrm{ms}$ depends on the accretion prescription adopted by \cite{guo2024electron}. As they discussed, accretion at two to three times the Eddington rate during Case BB mass transfer could produce more rapidly spinning recycled pulsars.

The \textit{G15} model begins with an idealized ONe core
at an ignition density of
$\log_{10}(\rho_{\rm c,ign}/{\rm g\,cm^{-3}})=9.90$
\citep{jones2016electron,jones2019remnants}.
Whether \textit{Set~4} reaches comparable ignition
conditions remains unknown. The similar core masses
therefore do not establish that \textit{Set~4} would
leave an ONeFe white dwarf. Following this progenitor
to oxygen ignition and modeling its deflagration
would allow the remnant mass, ejecta mass, and recoil
to be tested against our orbital constraints.

\section{Conclusion}
\label{con}
A tECSN origin for the companion of PSR~J1856$-$0039 is
compatible with the orbital constraints. After accounting
for gravitational-wave evolution, the pre-explosion mass
and period of \textit{Set~4} admit a solution with a minimum
kick of $23\,{\rm km\,s^{-1}}$ at a formation age of
173~Myr. At the same pre-explosion period, the
\textit{G15} tECSN mass budget also gives viable solutions.

If the nominal polarization-derived $5.9^\circ$ angle is
attributed to a kick-induced orbital tilt, the minimum
kick for \textit{Set~4} rises to
$68.3\,{\rm km\,s^{-1}}$, although this interpretation
is model dependent. The orbital solutions do not establish
that \textit{Set~4} undergoes a tECSN. Explosion simulations
are needed to determine whether it can leave a white dwarf
with the required mass, mass loss, and recoil.

\begin{acknowledgements}
We thank the anonymous referee for constructive comments that helped clarify the manuscript. MM acknowledges the research
programme Athena with project number 184.034.002, which is (partly)
financed by the Dutch Research Council (NWO). 
Haifan~Zhu acknowledges support from the China Scholarship Council (CSC; Grant No.~202506270166). Wei Wang thanks the NSFC (12133007) and the National Key Research and Development Program of China (Grants No. 2021YFA0718503 and 2023YFA1607901) for support.
\end{acknowledgements}

%\bibliographystyle{aasjournal}
%\begin{thebibliography}{}
%\bibliography{allref}{}
\bibliographystyle{aa}

\bibliography{allref}
%\end{document}

%\begin{appendix}
%\section{a}
%\setcounter{figure}{0}
%\label{app:LIGHT}

%\end{appendix}

\end{document}